\documentclass[10pt,twocolumn,letterpaper]{article}

\usepackage[pagenumbers]{cvpr} 

\newcommand{\posePSNR}{26.81}
\newcommand{\poseSSIM}{0.889}
\newcommand{\poseLPIPS}{0.115}
\newcommand{\poseCLIP}{0.967}
\newcommand{\poseKID}{0.004}
\newcommand{\poseRMSE}{2.347}
\newcommand{\poseAbsRel}{0.258}
\newcommand{\poseMIoU}{0.981}
\newcommand{\poseOA}{0.989}
\definecolor{cvprblue}{rgb}{0.21,0.49,0.74}
\usepackage[pagebackref,breaklinks,colorlinks,allcolors=cvprblue]{hyperref}

\def\confName{CVPR}
\def\confYear{2027}

\title{OASIS: Multi-Modal Oblique-to-Aerial Synthesis via Latent Spatial Priors in VLMs}

\author{
Yifan Mo$^{1}$ \quad Bingyi Sun$^{1}$ \quad Yihan Chang$^{1}$\\
Ran Zhang$^{2}$ \quad Youcheng Cai$^{1}$ \quad Ligang Liu$^{1}$\\
{\small $^{1}$University of Science and Technology of China \quad $^{2}$Tencent}
}

\begin{document}
\maketitle
\begin{abstract}
Oblique-to-aerial synthesis aims to infer top-down scene observations from oblique-view imagery, providing valuable geometric and semantic cues for urban understanding and 3D reconstruction. However, existing cross-view synthesis methods mainly focus on RGB generation and often struggle to preserve accurate layouts, geometry, and semantic consistency under large viewpoint changes. To address these challenges, we propose OASIS, a VLM-based multimodal framework that generates aerial RGB images, depth maps, and semantic layouts from a single oblique-view image. OASIS first performs Latent Spatial Understanding (LSU) by integrating oblique visual tokens, semantic prompts, and Pl\"ucker viewpoint embeddings into unified Spatial tokens, and then decodes them through DPT-Diffusion Multimodal Decoding (DDM), where a cross-attention DPT head preserves global structure and modality alignment while diffusion heads recover fine-grained details. We further construct a large-scale Oblique-to-Aerial Dataset containing 200,000 paired synthetic and real-world urban samples with dense multimodal supervision. Extensive experiments show that OASIS achieves superior visual fidelity, geometric accuracy, and semantic consistency over existing methods, and its multimodal outputs further benefit downstream 3D reconstruction. The code and dataset will be made publicly available upon acceptance.
\end{abstract}    
\section{Introduction}
\label{sec:intro}

    Cross-view image synthesis aims to infer target-view observations from a given source viewpoint while preserving the geometry, semantics, and appearance of the scene. It has direct implications for scene understanding, simulation, and urban-scale 3D reconstruction. Among possible target views, aerial imagery is particularly valuable because top-down observations reveal global structures such as building footprints and road layouts that are often occluded in ground-level views. As a result, aerial cross-view synthesis has attracted increasing attention for applications in urban planning~\cite{zhao2019exploring, zhou2025urbench}, disaster response~\cite{wang2023hierarchical, zhao2024see}, and urban reconstruction~\cite{hua2025sat2city, yao2025magiccity}.

\begin{figure}[t] 
    \centering 
	\includegraphics[width=\linewidth]{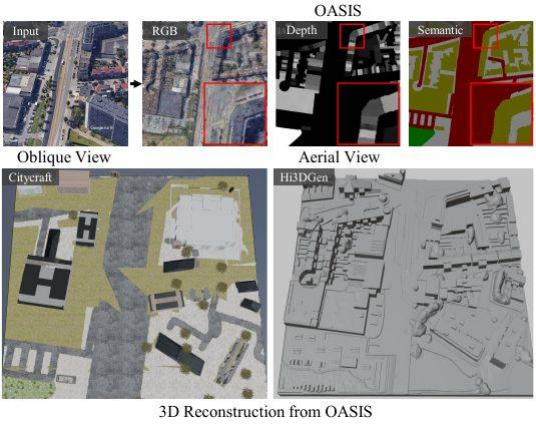}
	\caption{We present OASIS, a novel multimodal framework for oblique-to-aerial view synthesis based on Vision-Language Models (VLMs). Our method achieves high-quality oblique-to-aerial view synthesis with accurate visual and geometric consistency. Furthermore, we demonstrate that the generated aerial views can be seamlessly integrated with existing reconstruction methods to produce high-quality 3D scene reconstructions, highlighting the potential of OASIS for broader 3D content creation and downstream applications.}
	\label{fig1}
\end{figure}

    Most existing methods study ground-to-aerial synthesis, typically translating ground-level panoramas or perspective images into satellite-like RGB views with GAN- or diffusion-based generators~\cite{ye2025satellite, ye2025leveraging, lin2025geometry}. In contrast, this paper focuses on oblique-to-aerial synthesis. Oblique images captured by UAVs or aerial platforms occupy an intermediate regime between ground and nadir views: they observe facades, roofs, roads, and coarse scene layouts simultaneously, and therefore provide stronger geometric evidence with less severe occlusion ambiguity~\cite{tian2021uav}. Nevertheless, the task remains highly ill-posed. Large viewpoint changes collapse vertical structures into top-down layouts, visibility changes introduce unobserved regions, and visually plausible textures alone are insufficient for downstream reconstruction. Existing cross-view approaches~\cite{ye2025leveraging, li2024crossviewdiff} often formulate the problem primarily as RGB image generation. However, they lack explicit geometric and semantic constraints, often producing distorted layouts and inconsistent structures.

    Recent Vision-Language Models (VLMs)~\cite{bai2025qwen2, guo2025seed1} have demonstrated strong capabilities in visual perception, semantic abstraction, and spatial reasoning by learning from large-scale multimodal data~\cite{chen2024spatialvlm, cheng2024spatialrgpt, gholami2025spatial, lee2025perspective, song2025robospatial}. This raises a natural question: can the latent visual tokens of VLMs be activated as spatial priors for cross-view synthesis, rather than being used only as language-guided conditioning signals? We argue that VLM tokens contain implicit scene-level knowledge about object layout, geometry, and semantics, which can be elicited to infer aerial structures from oblique observations. However, this direction remains largely unexplored. Existing VLM-based spatial reasoning methods typically query VLMs through language responses, use their features as global semantic conditions, or evaluate spatial understanding in discriminative settings. In contrast, directly connecting VLM tokens to dense visual prediction heads treats these tokens as generative spatial representations that must support pixel-aligned RGB, depth, and semantic decoding under large viewpoint changes. To the best of our knowledge, such a token-to-dense-head formulation has not been explored for oblique-to-aerial multimodal synthesis. The main difficulty is therefore not only how to obtain large-scale aligned supervision, but also how to transform high-level VLM representations into spatially accurate outputs while preserving cross-modal consistency.

    To address these challenges, we propose \textbf{OASIS} (\textbf{O}blique-to-\textbf{A}erial \textbf{S}ynthesis via latent spat\textbf{I}al prior\textbf{S}), a VLM-based framework that reformulates oblique-to-aerial synthesis as latent spatial understanding. We first construct a large-scale \textbf{Oblique-to-Aerial Dataset} with 200,000 paired samples from both synthetic and real-world urban environments. The resulting dataset provides diverse urban configurations with paired RGB, depth, semantic, and camera information, enabling supervised multimodal learning under substantial viewpoint changes. Built on this dataset, OASIS is formulated with two key modules: (1) \textbf{Latent Spatial Understanding (LSU)}, which jointly conditions on the oblique image, semantic prompts, and Pl\"ucker embeddings of the viewpoint transformation to elicit the inherent spatial understanding capability of VLMs and infer unified Spatial tokens that are sufficiently expressive for diverse multimodal tasks; (2) \textbf{DPT-Diffusion Multimodal Decoding (DDM)}, which combines a cross-attention Dense Prediction Transformer (DPT) head with a diffusion head to decode these Spatial tokens into aerial RGB images, depth maps, and semantic layouts within a unified architecture. The DPT head preserves accurate global structures and modality-aligned layouts, while the diffusion head further recovers high-frequency textures and fine-grained visual details. Extensive experiments demonstrate that OASIS substantially outperforms existing methods in visual fidelity, geometric accuracy, and semantic consistency.

    In summary, our main contributions are as follows:
    \begin{itemize}
    \item We introduce \textbf{OASIS}, a VLM-based multimodal framework for oblique-to-aerial synthesis that generates aerial RGB images, depth maps, and semantic layouts from a single oblique-view image.

    \item We construct a large-scale \textbf{Oblique-to-Aerial Dataset} containing 200,000 paired synthetic and real-world urban samples, providing dense multimodal supervision and a comprehensive benchmark for future research on cross-view scene understanding and reconstruction.
    \end{itemize}

	\begin{figure*}[h]
		\centering
		\includegraphics[width=\linewidth]{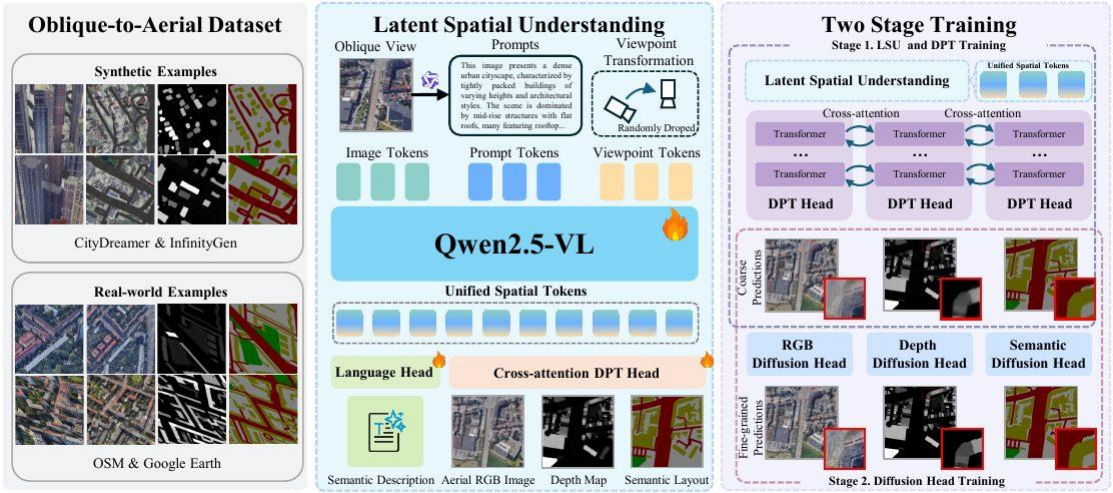}
		\caption{{\bfseries Overview of the proposed OASIS.} Given an input oblique-view image, a frozen Qwen2.5-VL model first extracts prompts, while the external camera parameters are encoded using Pl\"ucker embeddings. The image features, semantic tokens, and camera embeddings are then jointly projected into tokens and fed into a trainable Qwen2.5-VL backbone, which produces unified spatial tokens. Finally, a cross-attention-based DPT Head and a Diffusion Head decode these latent features into aerial views and a Language Head decode the features into semantic descriptions. Left: Examples from our constructed Oblique-to-Aerial Dataset, consisting of both synthetic and real-world data.}
		\label{fig:pipeline}
	\end{figure*}
\section{Related Work}
\label{sec:related}

\subsection{Cross-view and Novel View Synthesis}

Cross-view synthesis generates target-view images under large viewpoint, scale, and occlusion changes. Early ground-to-aerial methods mainly rely on conditional GANs. BridgeGAN~\cite{zhu2018generative} uses an intermediate homography view for ground-to-aerial synthesis, while Perspective Projection Transformation extends this formulation to UAV oblique-to-aerial imagery~\cite{tian2021uav}. GAN-based approaches often struggle with fine-grained geometry and textures.

Diffusion models improve generation by modeling one-to-many cross-view correspondences. Representative approaches incorporate GANs~\cite{li2024crossviewdiff}, explicit scene representations~\cite{qian2023sat2density}, language guidance~\cite{kothandaraman2023aerial,ye2025satellite}, curved viewpoint representations~\cite{ye2025leveraging}, bidirectional frameworks~\cite{lin2025geometry}, and hybrid 3DGS-diffusion pipelines~\cite{gao2025skyeyes,xu2025satellite}. They improve visual quality and geometric consistency but primarily target RGB synthesis through iterative generation.

Feed-forward novel view synthesis directly predicts target views without iterative optimization. LVSM~\cite{jin2024lvsm} uses a latent encoder-decoder, while LagerNVS~\cite{szymanowicz2026lagernvs} incorporates 3D-aware latent features to improve rendering quality and efficiency. These methods mainly address rendering from multiple calibrated views under moderate viewpoint changes, leaving large oblique-to-aerial transformations and joint RGB, depth, and semantic prediction insufficiently explored.

%
%

\subsection{Vision-language Models}

Vision-Language Models (VLMs) have evolved from vision-language representation learning~\cite{jia2021scaling,radford2021learning,yu2022coca} to instruction-following Large Vision-Language Models (LVLMs)~\cite{liu2023visual,carta2023grounding,bai2023qwen} through multimodal pre-training and instruction tuning. These models support visual understanding, semantic reasoning, and multimodal interaction. Recent studies extend VLMs to spatial reasoning~\cite{chen2024spatialvlm,cheng2024spatialrgpt,gholami2025spatial,lee2025perspective,song2025robospatial}, demonstrating their ability to reason about spatial relationships, object configurations, and scene geometry through latent semantic representations. However, existing studies primarily address spatial understanding, while the potential of VLMs for large-viewpoint geometric transformations and cross-view synthesis remains largely unexplored.

\subsection{3D Urban Reconstruction}

Procedural Content Generation (PCG) synthesizes urban scenes using predefined grammars and rules. Representative works incorporate procedural modeling~\cite{lin2023infinicity}, 3D Gaussian Splatting (3DGS)~\cite{li2025proc,kerbl20233d}, and LLM-driven scene programs~\cite{zhou2025scenex} to improve scalability and automation. However, handcrafted templates can limit visual realism and scene diversity.

Recent image-driven methods use neural rendering, diffusion, and VLMs. CityDreamer~\cite{xie2024citydreamer} reconstructs scenes from predicted layouts, while Sat2City~\cite{hua2025sat2city} and MagicCity~\cite{yao2025magiccity} use diffusion models and aerial-view supervision to improve geometric and semantic consistency. Other methods explore layout generation~\cite{deng2024citycraft}, image-to-3D mesh generation~\cite{ye2025hi3dgen}, object-aware reconstruction~\cite{chen2025sam}, and multimodal urban scene generation~\cite{zhang2024cityx}. Reconstructing large-scale outdoor urban scenes from a single image remains challenging because of viewpoint ambiguity, incomplete geometric observations, and scene complexity.
\section{Method}
\label{sec:method}
	\subsection{Problem Formulation}
The primary objective of oblique-to-aerial view synthesis is to generate a geometrically consistent and physically plausible top-down representation of an urban scene given an oblique input viewpoint. Formally, given an input oblique image $I_o \in {R}^{H \times W \times 3}$ and corresponding camera transformation matrix $T$, our framework $\mathcal{F}_{\theta}$ synthesizes a comprehensive aerial multi-modal representation $\{I_a, D_a, S_a\}$, consisting of the aerial RGB image $I_a$, depth map $D_a$, and semantic layout $S_a$:
\begin{equation}
\{I_a, D_a, S_a\} = \mathcal{F}_{\theta}(I_o, T) 
\end{equation}
OASIS also supports inference without $T$ using the same network parameters. Camera metadata are used offline for target construction and alignment, as detailed in the supplementary material.
\subsection{Overview}
We propose \textbf{OASIS}, a VLM-based framework for multimodal oblique-to-aerial synthesis. Given a single oblique-view image and the corresponding viewpoint transformation, OASIS predicts an aerial RGB image, depth map, and semantic layout within a unified pipeline. As summarized in Fig.~\ref{fig:pipeline}, the framework contains two core modules that follow the design described in the introduction. Section~\ref{sec:data} first describes our large-scale \textbf{Oblique-to-Aerial Dataset}. Section~\ref{sec:lsr} then introduces \textbf{Latent Spatial Understanding (LSU)}, which infers unified Spatial tokens from VLM features, semantic prompts, and Pl\"ucker viewpoint embeddings. Section~\ref{sec:ddm} presents \textbf{DPT-Diffusion Multimodal Decoding (DDM)}, which decodes these Spatial tokens into dense aerial modalities by combining a structure-preserving DPT head with a detail-enhancing diffusion head.

\subsection{Oblique-to-Aerial Dataset}
\label{sec:data}

To facilitate training and evaluation of OASIS, we construct a large-scale oblique-to-aerial cross-view dataset, with representative synthetic and real-world examples shown in Fig.~\ref{fig:pipeline}. The dataset consists of 200,000 paired synthetic and real-world urban samples. All data samples in our dataset adhere to a unified tuple format $\{I_a, D_a, S_a, e_a\} \leftrightarrow \{I_o, e_o\}$, where $e_o, e_a$ specifies the camera parameters. More details regarding dataset construction and sampling strategies are provided in the supplementary material.

\subsubsection{Synthetic Data}
To facilitate the understanding of the oblique-to-aerial view synthesis task by the network, we employ existing 3D generation methods to construct a subset of highly structured 3D scene data, enabling the network to more effectively learn and generalize the underlying mapping relationships. To provide pixel-aligned dense annotations for geometric pre-training, we leverage state-of-the-art 3D urban the procedural generation and synthesis frameworks, namely CityDreamer~\cite{xie2024citydreamer} and InfinityGen~\cite{raistrick2023infinite}. CityDreamer~\cite{xie2024citydreamer} specializes in generating unbounded, highly realistic 3D cities with decoupled modeling of building instances and background environments. In contrast, InfinityGen~\cite{raistrick2023infinite} enables procedural generation of infinite photorealistic worlds accompanied by rich geometric annotations. By defining simulated camera trajectories within these generated 3D environments, we systematically render paired oblique and aerial views, together with their corresponding ground-truth depth and semantic maps. This rigorous rendering pipeline yields 100,000 high-fidelity synthetic data pairs. These synthetic data facilitate the network in establishing an initial mapping relationship between the inputs and outputs of the task, serving as foundational data at the beginning of training and thereby providing more suitable initial weights for subsequent training.

The synthetic subset comprises 20,000 generated scenes, each contributing five paired views. The supplementary material provides further details of scene generation and camera sampling.
\subsubsection{Real-world Data}
To enhance the generalization to authentic urban layouts and complex real-world textures, we collect an additional 100,000 real-world data pairs by carefully aligning OSM~\cite{vargas2020openstreetmap} with Google Earth Studio~\cite{tanner1998clipmap}. Google Earth~\cite{tanner1998clipmap} provides unparalleled global coverage, offering realistic urban imagery and accurate 3D geographical contexts across diverse perspectives. We extract source visual data from Google Earth~\cite{tanner1998clipmap} and spatially align it with the rasterized multimodal maps from OSM~\cite{vargas2020openstreetmap}. Specifically, the aligned OSM dataset contributes accurate height fields (primarily representing building elevations) and dense semantic layouts across five principal categories: roads, buildings, green spaces, construction sites, and water areas.

During data collection, we systematically sample 200 major cities worldwide. Within each city, we select 100 distinct geographic regions, from which five cross-view pairs are captured. For the aerial target views, the simulated camera altitude is constrained between 1,000 and 2,000 meters to ensure a macro-level top-down perspective. For the corresponding source oblique views, the camera inclination angles are randomly sampled between $45^{\circ}$ and $60^{\circ}$ to ensure sufficient observation of building facades and vertical structures. This alignment and sampling protocol results in 100,000  real-world data pairs with high alignment quality. These real-world data further enhance the realism of the generated outputs after the network acquires an initial understanding of the oblique-to-aerial view synthesis task, thereby preventing the network from merely learning the statistical patterns of synthetic-data generation methods.

OSM-derived annotations are automatically generated and may contain noise. Target modalities are aligned to the source-camera footprint, and invalid or low-information samples are filtered out. Training and evaluation are separated by city. Construction, filtering, and split details are provided in the supplementary material.

\subsection{Latent Spatial Understanding}
\label{sec:lsr}
As illustrated in Fig.~\ref{fig:pipeline}, OASIS adopts a unified VLM-based encoder-decoder architecture built upon Qwen2.5-VL~\cite{bai2025qwen2}. Our motivation is to bridge the gap between the high-level spatial knowledge encoded in VLM tokens and the pixel-aligned outputs required by oblique-to-aerial synthesis. Directly using VLM features as generic conditions provides semantic guidance, but does not explicitly ask the VLM to reason about how oblique observations should be reorganized into a top-down spatial layout. OASIS therefore performs token-level latent spatial reasoning before dense decoding: the latent visual tokens extracted from the oblique image are augmented with semantic prompts and viewpoint transformation cues, and then transformed into unified Spatial tokens. This design treats VLM tokens as active spatial priors rather than passive conditioning features, thereby eliciting the inherent spatial understanding capability of VLMs for multimodal dense prediction.

The goal of \textbf{Latent Spatial Understanding (LSU)} is to make high-level VLM representations spatially decodable for RGB synthesis, depth prediction, and semantic layout estimation. Given the input oblique image $I_o$, the VLM encoder extracts latent image tokens $Z_o$, which provide rich visual and semantic abstractions of the observed scene. We further feed $I_o$ into the pretrained Qwen2.5-VL~\cite{bai2025qwen2} to generate a textual scene description $p$, which is tokenized and encoded as semantic prompt tokens $Z_p$ to provide explicit scene-level anchors. To describe the large viewpoint transformation from the oblique camera to the aerial camera, we encode the camera transformation $T$ using Pl\"ucker embeddings~\cite{griffiths2014principles}. For each image viewpoint, the Pl\"ucker representation describes the corresponding viewing direction and moment, yielding a viewpoint embedding token $E_T$. LSU then fuses visual, semantic, and viewpoint-conditioned information:
\begin{equation}
Z_s = \mathrm{LSU}(Z_o, Z_p, E_T),
\end{equation}
where $Z_s$ denotes the unified Spatial tokens. These tokens serve as the interface between the VLM backbone and the dense visual prediction heads: they retain the semantic abstraction of VLM features, inject viewpoint-aware geometric cues, and organize the latent representation into a form that can be decoded into consistent aerial RGB, depth, and semantic outputs.
The frozen prompt generator and the progressively fine-tuned LSU backbone are separate uses of Qwen2.5-VL. Their token construction and feature extraction are detailed in the supplementary material.


    \begin{figure*}[h]
		\centering
		\includegraphics[width=\linewidth]{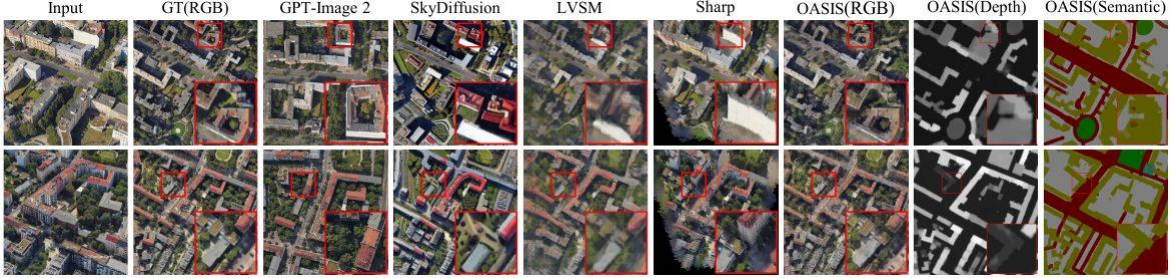}
		\includegraphics[width=\linewidth]{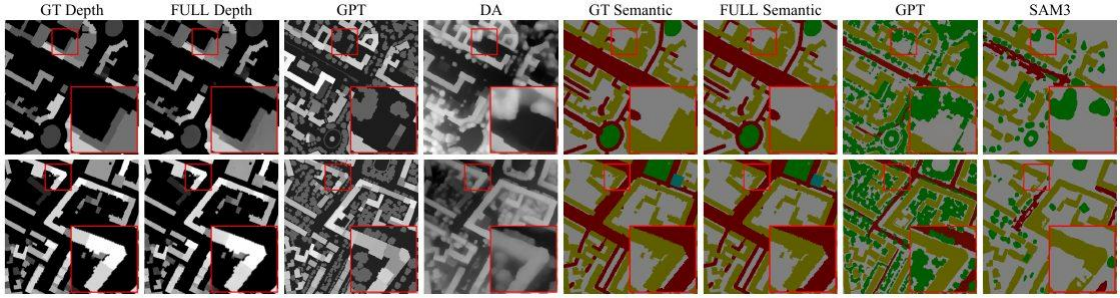}
		\caption{Qualitative comparisons on the evaluation set. Top: RGB synthesis comparisons and multimodal outputs of OASIS. Bottom: depth (left) and semantic (right) comparisons. OASIS (FULL) uses oblique RGB input, while the depth and semantic baselines use ground-truth aerial RGB input. DA and GPT denote Depth Anything V2 and GPT-image-2, respectively. Enlarged local details are shown in the lower-right insets. More results are provided in the supplementary material.}
		\label{fig3}
	\end{figure*}

\subsection{DPT-Diffusion Multimodal Decoding}
\label{sec:ddm}
\textbf{DPT-Diffusion Multimodal Decoding (DDM)} transforms the Spatial tokens $Z_s$ into dense aerial outputs. DDM contains two complementary heads. The first is a cross-attention Dense Prediction Transformer (DPT)~\cite{ranftl2021vision} head, which provides stable and spatially accurate multimodal predictions. It consists of three parallel branches for the aerial RGB image $I_a$, depth map $D_a$, and semantic layout $S_a$. To prevent the modalities from drifting apart, we interleave cross-attention layers among the branches, allowing appearance, geometry, and semantics to exchange structural information during decoding. This produces coarse but well-aligned predictions:
\begin{equation}
\{\tilde{I}_a, \tilde{D}_a, \tilde{S}_a\} = \mathrm{CrossAttDPT}(Z_s).
\end{equation}

Each DPT branch attends to the other two modalities through residual cross-attention. Decoder configurations and attention formulations are provided in the supplementary material.
The second component consists of three independent diffusion heads based on Ominicontrol~\cite{tan2025ominicontrol}, separately dedicated to RGB, depth, and semantic refinement. Each diffusion head is conditioned on the textual scene description and its corresponding DPT prediction. While the DPT head preserves global structure and modality alignment, the diffusion heads further restore high-frequency textures, sharp boundaries, and fine-grained local details for each modality. Formally, the final multimodal outputs are obtained as:
\begin{equation}
\begin{array}{l}
I_a = \mathrm{Diff}_{rgb}(p, \tilde{I}_a),\\
D_a = \mathrm{Diff}_{depth}(p, \tilde{D}_a),\\
S_a = \mathrm{Diff}_{sem}(p, \tilde{S}_a).
\end{array}
\end{equation}
By coupling a deterministic DPT decoder with modality-specific diffusion heads, DDM balances geometric accuracy with detail recovery, matching the requirements of oblique-to-aerial RGB, depth, and semantic synthesis. We adopt the Language Head from Qwen2.5-VL for semantic description inference and jointly fine-tune it with the proposed framework.


    \begin{figure*}[h]
		\centering
		\includegraphics[width=\linewidth]{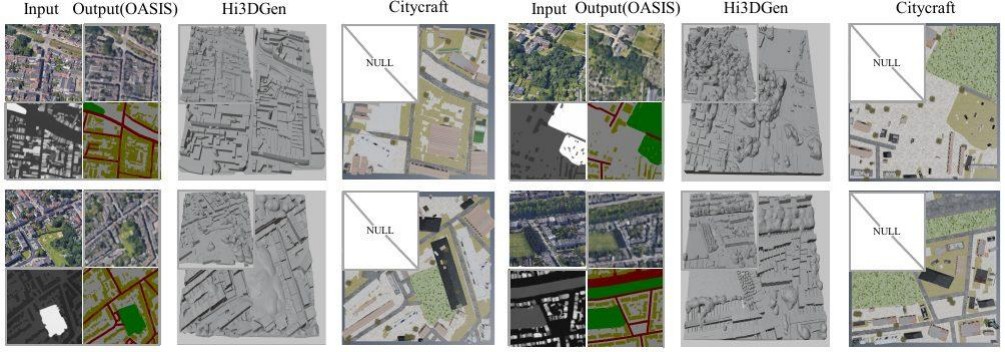}
		\caption{Qualitative comparisons of OASIS on the evaluation set for 3D reconstruction. The 3D reconstruction results obtained from the outputs of OASIS are shown in the figure, while the upper-left corner presents the reconstruction results directly generated from the original oblique RGB views. Since Citycraft requires semantic layouts as input for reconstruction, directly using the original oblique RGB views leads to reconstruction failure, which is indicated in the figure.}
		\label{fig4_5}
	\end{figure*}

\subsection{Training Strategy}
To effectively train OASIS, we adopt a two-stage training strategy. In the first stage, we optimize the multimodal outputs of the DPT decoder using dense supervision losses and a self-supervised semantic consistency constraint:
\begin{equation}
\mathcal{L}_{stage1} = \lambda_{rgb} \mathcal{L}_{rgb}^{dpt}  + \lambda_{depth}  \mathcal{L}_{depth}^{dpt}  + \lambda_{sem}  \mathcal{L}_{sem}^{dpt}  + \lambda_{ssl}  \mathcal{L}_{ssl}^{dpt} ,
\end{equation}
where $\lambda_{rgb}$, $\lambda_{depth}$, $\lambda_{sem}$, and $\lambda_{ssl}$ are balancing weights, with $\lambda_{ssl}$ initialized to zero and activated after a predefined number of iterations. $\mathcal{L}_{rgb}^{dpt}$ denotes the $L_1$ loss, $\mathcal{L}_{depth}^{dpt}$ uses the Scale-Invariant (SI) loss, and $\mathcal{L}_{sem}^{dpt}$ adopts the Cross-Entropy (CE) loss. Inspired by self-guided training~\cite{yue2026understand}, we introduce a self-supervised semantic consistency loss $\mathcal{L}_{ssl}^{dpt}=1-\cos(\Phi(I_o), \Phi(I_a))$, where $\Phi(\cdot)$ denotes the pretrained Qwen2.5-VL feature extractor~\cite{bai2025qwen2}. We employ a fixed textual prompt for both oblique and aerial views, instructing Qwen2.5-VL to describe the objects and semantic attributes of the outdoor urban scene. This loss encourages the generated aerial outputs to preserve global semantic consistency with the input oblique observation. The language head is separately fine-tuned with OSM-derived semantic layout annotations following supervised fine-tuning pipeline of Qwen2.5-VL.

Depth is normalized and semantic labels are encoded as one-hot maps for continuous refinement, with invalid depth pixels masked during optimization. Representation details are provided in the supplementary material.

In the second stage, we optimize the three modality-specific diffusion heads with the conditional diffusion refinement objective:
\begin{equation}
\mathcal{L}_{stage2} = \lambda_{rgb} \mathcal{L}_{rgb}^{diff} + \lambda_{depth} \mathcal{L}_{depth}^{diff} + \lambda_{sem} \mathcal{L}_{sem}^{diff}
\end{equation}
where $\mathcal{L}_{rgb}^{diff}$, $\mathcal{L}_{depth}^{diff}$, and $\mathcal{L}_{sem}^{diff}$ denote the modality-specific diffusion objectives for RGB, depth, and semantic refinement, respectively. The detailed formulation of the conditional diffusion optimization is provided in the supplementary material.

Each diffusion head is trained with conditional flow matching and initialized from its corresponding DPT prediction at inference. The objective and sampling procedure are detailed in the supplementary material.


\begin{table}[t]
	\centering
	\footnotesize
	\caption{Quantitative results for oblique-to-aerial synthesis.}
	\label{tab:freq}
	\setlength{\tabcolsep}{1.5mm}{
    \setlength{\tabcolsep}{2.2mm}
	\begin{tabular}{lccccc}
		\toprule
		Method & PSNR${\uparrow}$ & SSIM${\uparrow}$ & LPIPS${\downarrow}$ & CLIP${\uparrow}$ & KID${\downarrow}$ \\
		\midrule
		SVC & 11.89 & 0.127 & 0.568 & 0.877 & 0.059\\
		Sharp & 11.16 & 0.197 & 0.652 & 0.849 & 0.071\\
		SkyDiffusion & 12.04 & 0.103 & 0.703 & 0.706 & 0.143\\
		SkyDiffusion* & 12.54 & 0.227 & 0.577 & 0.862 & 0.051\\
		GPT-image-2 & 12.05 & 0.162 & 0.767 & 0.885 & 0.041\\
		Aerialdiffusion & 11.88 & 0.140 & 0.669 & 0.716 & 0.179\\
		LVSM & 13.86 & 0.163 & 0.793 & 0.625 & 0.466\\
        LVSM* & 15.42 & 0.212 & 0.535 & 0.808 & 0.086\\
		LagerNVS & 14.90 & 0.385 & 0.989 & 0.633 & 0.518\\
        LagerNVS* & 16.13 & 0.408 & 0.790 & 0.728 & 0.260\\
		OASIS & \textbf{26.05} & \textbf{0.908} & \textbf{0.136} & \textbf{0.935} & \textbf{0.033}\\
        \midrule
        OASIS (w/ pose) & \posePSNR & \poseSSIM & \poseLPIPS & \poseCLIP & \poseKID\\
		\bottomrule
	\end{tabular}}
    \vspace{2pt} 
    \parbox{\linewidth}{\footnotesize {Note:} The asterisk (*) indicates the finetuned version.}
    \parbox{\linewidth}{\footnotesize OASIS and OASIS (w/ pose) share weights and differ only in pose input at inference.}
\end{table}

\section{Experiments}
\label{sec:experiments}
	\subsection{Experimental Setup}
\textbf{Implementation.} We adopt Qwen2.5-VL~\cite{bai2025qwen2} as the backbone of our unified VLM-based framework and initialize it with the corresponding pretrained weights. In the first training stage, we first freeze the VLM parameters and train the remaining modules for 30 epochs. We then unfreeze the last four VLM layers for another 30 epochs, followed by the last eight layers for an additional 30 epochs. We set $\lambda_{rgb}=\lambda_{depth}=\lambda_{sem}=1$ and enable $\lambda_{ssl}=0.05$. In the second stage, we train each diffusion head for 10 epochs. All experiments are conducted on a single NVIDIA A800 GPU with 80 GB of memory, and the full training process takes approximately one week.

\textbf{Refinement Settings.} All three diffusion heads use partial-noise initialization from the corresponding DPT predictions, with $t_0=0.8$ and 20 Euler integration steps. The modality-specific representations and conditional flow-matching formulation are detailed in the supplementary material.

\textbf{Evaluation Dataset and Metrics.} Following the collection and alignment procedure described in Section~\ref{sec:data}, we curate an evaluation set of 1,500 real-world oblique-to-aerial pairs from held-out cities using OSM~\cite{vargas2020openstreetmap} and Google Earth~\cite{tanner1998clipmap}. We evaluate aerial RGB synthesis using PSNR, SSIM, LPIPS, CLIP, and KID. Depth prediction is evaluated using RMSE and Abs-Rel. Semantic layout estimation is evaluated using mIoU and OA. To enable OASIS to operate without camera calibration, we randomly drop the Pl\"ucker embeddings during training, encouraging LSU to learn spatial representations that do not rely on explicit viewpoint information. In the default comparison, all methods are evaluated without camera-pose input at inference. We separately report \emph{OASIS (w/ pose)} using the same trained checkpoint and otherwise identical inference settings as the default OASIS configuration in Table~\ref{tab:freq}, with camera-pose conditioning as the only change.

\textbf{Geographic Evaluation Protocol.} The 1,500 evaluation pairs come from cities held out from training. All retained regions and views from each city are assigned to a single split, so training and evaluation share no cities, city-grid regions, or aerial targets. The depth and semantic references are automatically generated from OSM using the same annotation pipeline as the training data. The supplementary material provides the geographic grouping procedure, alignment details, and quality-control criteria.

\subsection{Oblique-To-Aerial View Synthesis}
\textbf{Baselines.} We compare OASIS with representative oblique-to-aerial and cross-view synthesis methods, including Sharp~\cite{mescheder2025sharp}, SVC~\cite{zhou2025stable}, SkyDiffusion~\cite{ye2025leveraging}, GPT-image-2~\cite{openai_gptimage2_2025}, AerialDiffusion~\cite{kothandaraman2023aerial}, LVSM~\cite{jin2024lvsm}, and LagerNVS~\cite{szymanowicz2026lagernvs}. For SkyDiffusion, LVSM, and LagerNVS, we additionally report fine-tuned variants (denoted with *), trained on our dataset to adapt oblique-to-aerial synthesis task.

For aerial depth prediction, we compare with Depth Anything V2~\cite{yang2024depthv2} and GPT-image-2~\cite{openai_gptimage2_2025}. For semantic layout estimation, we compare with SAM3~\cite{carion2026sam} and GPT-image-2~\cite{openai_gptimage2_2025}. These baselines take the corresponding ground-truth aerial RGB image as input, whereas OASIS (FULL) takes an oblique RGB image. Further evaluation details are provided in the supplementary material.

\textbf{Results.} Quantitative results are reported in Table~\ref{tab:freq}. OASIS achieves the best performance across all RGB synthesis metrics, obtaining higher PSNR, SSIM and CLIP as well as lower LPIPS and KID than competing methods. These results demonstrate that our framework more accurately preserves the target aerial appearance and global structure under large viewpoint changes.

Qualitative comparisons in Fig.~\ref{fig3} further show that OASIS produces more precise aerial layouts with sharper local details and fewer structural artifacts. Moreover, unlike existing RGB-only cross-view synthesis methods, OASIS simultaneously predicts depth maps and semantic layouts, providing richer multimodal outputs for downstream scene understanding and reconstruction.

Table~\ref{tab:depth_sem_comparison} reports the depth and semantic comparisons. OASIS achieves lower depth errors and higher semantic accuracy than the evaluated baselines that take ground-truth aerial RGB images as input.

Figure~\ref{fig3} presents qualitative comparisons of the synthesized aerial depth maps and semantic layouts against predictions obtained from ground-truth aerial RGB inputs.

\begin{table}[t]
    \centering
    \scriptsize
    \caption{Quantitative comparisons of aerial depth and semantic outputs.}
    \label{tab:depth_sem_comparison}
    \setlength{\tabcolsep}{0.6mm}
    \begin{tabular*}{\linewidth}{@{\extracolsep{\fill}}l|cc@{\hspace{4pt}\makebox[1.2pt][c]{}\hspace{4pt}}l|cc@{}}
        \toprule
        Method & RMSE$\downarrow$ & Abs-Rel$\downarrow$ &
        \makebox[0pt][r]{%
        	\makebox[9.2pt][c]{%
        		\smash{\vrule width\arrayrulewidth height 9.3pt depth 38.5pt}%
        	}%
        }Method & mIoU$\uparrow$ & OA$\uparrow$ \\
        \midrule
        Depth Anything V2 & 6.56 & 0.684 & SAM3 & 0.2481 & 0.5649 \\
        GPT-image-2 & 6.47 & 0.629 & GPT-image-2 & 0.2479 & 0.5233 \\
        \midrule
        OASIS (FULL) & \textbf{2.27} & \textbf{0.070} & OASIS (FULL) & \textbf{0.5070} & \textbf{0.8910} \\
        \bottomrule
    \end{tabular*}
    \par\smallskip
    \parbox{\linewidth}{Left: depth. Right: semantics. Baselines use ground-truth aerial RGB. OASIS (FULL) uses oblique RGB without pose.}
\end{table}

\subsection{Application on 3D Reconstruction}
We further evaluate the usefulness of OASIS for downstream 3D reconstruction. As shown in Fig.~\ref{fig4_5}, we feed the generated aerial RGB images into Hi3DGen~\cite{ye2025hi3dgen} and the generated semantic layouts into CityCraft~\cite{deng2024citycraft} to reconstruct the corresponding urban scenes. Compared with reconstructions from the original oblique RGB inputs alone, the multimodal outputs produced by OASIS provide more complete top-down structure and clearer semantic guidance, leading to noticeably improved reconstruction quality.


\subsection{Ablation Studies}

\begin{figure}[h]
	\centering
	\includegraphics[width=1.00\linewidth]{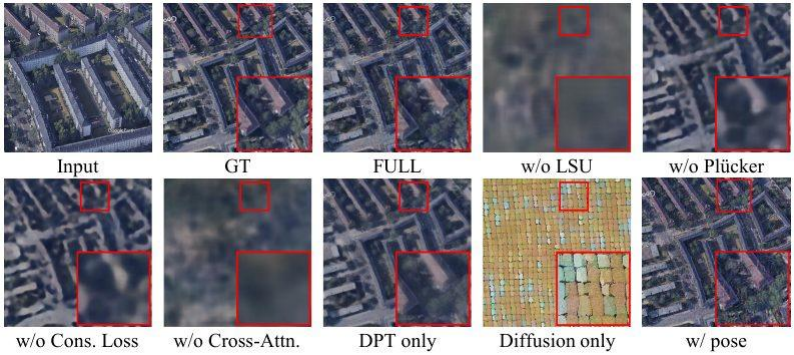}
	\caption{Ablation study of the proposed OASIS framework, including LSU, Pl\"ucker embeddings, consistency loss, and DPT-Diffusion Multimodal Decoding. We additionally show results with camera pose input at inference (w/ pose).}
	\label{fig6}
\end{figure}

We conduct ablation studies to verify the key design choices in OASIS. Specifically, we evaluate the variant without LSU, remove the Pl\"ucker viewpoint embeddings, remove the semantic consistency loss, and analyze several variants of \textbf{DPT-Diffusion Multimodal Decoding (DDM)}. Quantitative results are reported in Table~\ref{tab:ablation}, and visual comparisons are shown in Fig.~\ref{fig6}.

\textit{Effects of LSU.} In the w/o LSU variant, we keep only Vision Transformer (ViT)~\cite{bai2025qwen2}, the Vision Encoder of Qwen2.5-VL. This variant can still extract high-level visual features from the oblique image, but lacks the explicit mechanism for forming unified Spatial tokens. As a result, it provides weaker support for large-viewpoint transformation and multimodal dense prediction.

\textit{Effects of Pl\"ucker embeddings.} 
We remove the Pl\"ucker embeddings from LSU during training while keeping the remaining architecture and inference settings unchanged. Without the training-time viewpoint transformation prior, the model has difficulty learning the correspondence between oblique observations and the target aerial coordinate system, leading to distorted building footprints, less reliable road layouts, and degraded depth and semantic predictions.

\begin{table}
	\caption{Ablation studies of the proposed OASIS framework.}
	\label{tab:ablation}
	\scriptsize
	\centering
	\setlength{\tabcolsep}{1.6mm}{
    \setlength{\tabcolsep}{1.3mm}
	\begin{tabular}{l|cc|cc|cc}
		\toprule
			&\multicolumn{2}{c|}{RGB Images}&\multicolumn{2}{c|}{Depth Maps}&\multicolumn{2}{c}{Semantic Layouts}\\
		\midrule
		Method&PSNR${\uparrow}$&SSIM${\uparrow}$&RMSE${\downarrow}$&Abs-Rel${\downarrow}$&mIoU${\uparrow}$&OA${\uparrow}$\\
		\midrule
		w/o LSU&14.86&0.383&64.881&1.581&0.002&0.137\\
		w/o Pl\"ucker&19.75&0.473&20.939&0.307&0.013&0.327\\
		w/o Cons. Loss&19.15&0.456&25.227&0.432&0.011&0.294\\
		w/o Cross-Attn.&16.56&0.400&174.623&7.996&0.001&0.144\\
		DPT only&24.12&0.811&9.071&0.144&0.054&0.602\\
        Diffusion only&9.41&0.090&121.308&5.761&0.002&0.163\\
        FULL&{\bfseries 26.05}&{\bfseries 0.908}&{\bfseries 4.333}&{\bfseries 0.070}&{\bfseries 0.507}&{\bfseries 0.891}\\
        \midrule
        OASIS (w/ pose)&\posePSNR&\poseSSIM&\poseRMSE&\poseAbsRel&\poseMIoU&\poseOA\\
		\bottomrule 
	\end{tabular}}
    \par\smallskip
    \parbox{\linewidth}{\scriptsize FULL and OASIS (w/ pose) share weights and differ only in pose input at inference. The w/o Pl\"ucker variant removes viewpoint conditioning during training.}
\end{table}

\textit{Effects of Inference-Time Camera Conditioning.} We compare FULL with OASIS (w/ pose) using identical model weights to isolate the contribution of camera information at test time. Table~\ref{tab:ablation} evaluates this comparison for RGB, depth, and semantic outputs, and its RGB entries correspond to the same evaluation reported in Table~\ref{tab:freq}. This experiment complements the w/o Pl\"ucker ablation: the latter removes viewpoint conditioning during training, whereas the new comparison changes only the inference-time condition. The comparison assesses whether explicit viewpoint information benefits the predictions without changing the learned parameters.

\textit{Effects of Consistency loss.} We remove the self-supervised semantic consistency loss used in the first training stage. This variant weakens the semantic alignment between the input oblique image and the generated aerial outputs, especially in complex urban regions where visually plausible textures may conflict with the underlying scene semantics.

\textit{Effects of DPT-Diffusion Multimodal Decoding.} We further evaluate three variants of DDM: removing cross-attention from the DPT branches, using only the cross-attention DPT decoder, and conditioning the diffusion heads only on the spatial tokens. Removing cross-attention reduces information exchange among RGB, depth, and semantic branches, producing less consistent modality boundaries. The DPT-only variant preserves global structures but lacks fine-grained details, while the diffusion-only variant improves local appearance but is less stable in geometry and semantic layout. These results demonstrate that DPT and diffusion are complementary, with DPT providing structural alignment and diffusion enhancing high-frequency details.

\section{Conclusion}
\label{sec:conclusion}
	\,\,\,\,\, We present OASIS, a VLM-based framework that infers unified spatial tokens via Latent Spatial Understanding and decodes aerial RGB, depth, and semantic layouts through DPT-Diffusion Multimodal Decoding. We also introduce a large-scale Oblique-to-Aerial Dataset with 200,000 paired synthetic and real-world samples for dense multimodal supervision. Extensive experiments validate the effectiveness of OASIS, and integrating 3D reconstruction into the latent VLM framework remains a promising direction.
\section*{LLM Usage Statement}
\label{sec:LLM}
OpenAI Codex assisted with organizing the manuscript, editing language, checking correspondence between the description and the implementation, and preparing LaTeX sources. The authors are responsible for validating the method, experiments, citations, and final claims.

{
    \small
    \bibliographystyle{ieeenat_fullname}
    \bibliography{sample-base}
}


\end{document}



\setcounter{page}{1}
\maketitlesupplementary

\newsavebox{\supporiginalpagebox}
\newlength{\suppcanvaswidth}
\newlength{\suppcanvasheight}

\setlength{\suppcanvaswidth}{8.5in}
\setlength{\suppcanvasheight}{11in}

\newcommand{\supporiginalpdfpage}[3]{%
	\clearpage
	
	\sbox{\supporiginalpagebox}{%
		\includegraphics[page=#2]{#1}%
	}%
	
	\ifdim\wd\supporiginalpagebox>\suppcanvaswidth\relax
	\sbox{\supporiginalpagebox}{%
		\includegraphics[
		page=#2,
		width=\suppcanvaswidth
		]{#1}%
	}%
	\fi
	
	\ifdim\dimexpr
	\ht\supporiginalpagebox+\dp\supporiginalpagebox
	\relax>\suppcanvasheight\relax
	\sbox{\supporiginalpagebox}{%
		\includegraphics[
		page=#2,
		height=\suppcanvasheight
		]{#1}%
	}%
	\fi
	
	\setlength{\paperwidth}{\suppcanvaswidth}%
	\setlength{\paperheight}{\suppcanvasheight}%
	\pdfpagewidth=\paperwidth
	\pdfpageheight=\paperheight
	
	\thispagestyle{empty}%
	\AddToShipoutPicture*{%
		\AtPageCenter{%
			\makebox(0,0){%
				\usebox{\supporiginalpagebox}%
			}%
		}%
	}%
	
	\null
	\phantomsection
	#3%
	\clearpage
}

\label{sec:appendix}

\section{Oblique-to-Aerial Dataset}
\label{app:dataset}

This section provides additional details about the construction of the
Oblique-to-Aerial Dataset used by OASIS. The dataset is designed to
support large-baseline cross-view learning from a single oblique urban image
to a top-down aerial representation. Each sample is organized around a common
city-grid index and contains an oblique RGB image, an aerial RGB image, an
aerial depth map, an aerial semantic layout, and camera metadata. This unified
organization lets the Google Earth rendering pipeline and the OSM annotation
pipeline produce aligned modalities for the same geographic location.

\subsection{Data Sources}
\label{app:dataset:sources}

The dataset contains both synthetic and real-world samples, with 100,000
synthetic data pairs and 100,000 real-world data pairs. For the synthetic
subset, we use existing 3D urban generation and rendering frameworks,
including CityDreamer~\cite{xie2024citydreamer} and
InfinityGen~\cite{raistrick2023infinite}, to generate urban scenes in batch.
In total, we generate 20,000 synthetic scenes. For each reconstructed scene,
we render five oblique-to-aerial data pairs, where each pair contains an
oblique RGB image and its corresponding aerial RGB, depth, and semantic
supervision. These synthetic scenes provide paired oblique and aerial views
together with dense supervision, and are used to expose the model to clean
geometric correspondences before training on real-world imagery.

For the real-world subset, the visual observations are rendered from Google
Earth Studio, while the aerial semantic layouts and depth maps are generated
from OpenStreetMap (OSM) data~\cite{vargas2020openstreetmap}. Google Earth
provides realistic urban appearance and 3D city geometry for both oblique and
top-down RGB frames. OSM provides vector map elements such as roads, building
footprints, land-use regions, green areas, construction regions, and water
areas. Following common OSM-based urban scene construction
practice~\cite{xie2024citydreamer}, we rasterize these vector elements into
dense semantic layouts and depth maps. We further use Carto no-label map tiles
as an auxiliary source to improve the identification of water and green regions
that may be incomplete in the raw OSM vector annotations. We designate this
subset as real-world data, as it is constructed from real geographic regions
and rendered using Google Earth Studio. Since OSM-derived annotations may still
contain certain imperfections, the resulting semantic layouts and depth maps should be
regarded as automatically generated supervision rather than manually verified
ground truth, and may introduce moderate annotation noise.

\subsection{Real-World Dataset Construction}
\label{app:dataset:pipeline}

The real-world data construction pipeline starts from city-level geographic
sampling. We first select about 200 major cities with available Google Earth 3D
content and organize each city into a regular grid. Concretely, each city is
represented by a $10 \times 10$ grid of candidate centers.
Adjacent grid centers are spaced by approximately 1 km in both latitude and
longitude directions, producing 100 geographically indexed regions per city.
Each grid cell is assigned a unique city-grid identifier consisting of a city
index and a row-column grid index. This identifier is shared by all modalities
and metadata records. Since five oblique views are retained for each grid
center, this city-grid sampling protocol yields 100,000 real-world
oblique-to-aerial data pairs.

For each grid center, we download OSM data within a fixed geographic radius
using Overpass, with the OSM map API as fallback sources. The downloaded OSM
extract is converted into an uncropped aerial semantic layout and 
depth map. Specifically, the OSM data provide the actual elevation of buildings and terrain surfaces. To convert this elevation field into the depth map used in our model, we compute the depth value at each pixel as the vertical difference between the aerial camera and the ground surface:
\begin{equation}
    D(x,y) = H_{\text{camera}}-H_{\text{OSM}}(x,y),
\end{equation}
where $H_{\text{camera}}$ denotes the aerial camera altitude in the NED frame and  
$H_{\text{OSM}}(x,y)$ is the OSM-derived elevation at pixel $(x,y)$.
The semantic labels include road, building, green spaces,
construction, water areas, and other background regions. 
The output of this stage includes metadata
recording the pixel resolution and geographic bounds of the generated aerial
maps.

In parallel, we generate camera trajectories for rendering within Google Earth Studio. For each
grid center, the first 180 frames correspond to oblique cameras moving around
the center on a circular path, and the final frame is a nadir aerial reference
view. The oblique camera yaw changes with the circular position, while the
aerial camera is placed above the same grid center. To increase viewpoint
diversity, we use multiple camera templates with different oblique heights,
horizontal radii, aerial heights, and pitch angles. The templates cover
oblique heights from 230 m to 350 m, camera-to-center radii from 297 m to
391 m, aerial heights from 1050 m to 1810 m, and pitch angles from
approximately $46^\circ$ to $60^\circ$. All these parameters are defined in the North-East-Down (NED) coordinate frame, where the Down axis points toward the Earth's center. For each grid center, we also query
Open-Meteo Elevation and then add the local terrain elevation to the base camera
heights before writing the Google Earth Studio camera configuration. We then automatically import the generated trajectories into Google Earth Studio via scripts and render the corresponding frames, enabling efficient acquisition of the 100,000 real-world data pairs. This
per-center elevation compensation avoids systematic camera-height errors in
cities or regions with non-negligible terrain elevation.

After Google Earth Studio rendering, the top-down frame is saved as the aerial
RGB target, and the 180 oblique frames are divided into five angular segments.
One frame is randomly selected from each segment, so each grid center keeps
five oblique RGB inputs with broad azimuth coverage. The camera metadata are
synchronized with the selected frames and store the oblique-to-aerial extrinsic
transformation for each retained oblique view.

\paragraph{Canonical aerial target.}
For the default inference setting, we define a canonical aerial target centered at the camera footprint, which is the intersection of the source optical axis with the ground plane. The camera pose is rotated around this footprint within the plane spanned by the optical axis and the vertical direction until the optical axis points vertically downward. The resulting aerial camera shares the same footprint as the source view. Camera metadata are used offline to construct and align these targets and are withheld from the model in the default inference setting.

\subsection{Spatial Alignment and Quality Control}
\label{app:dataset:alignment}

The two data sources are aligned through a geometry-aware cropping procedure.
For each retained oblique view, we crop the corresponding aerial RGB image,
OSM-derived depth map, and OSM-derived semantic layout according to the projected
ground footprint of the oblique camera. The cropped aerial modalities are then
resized to a fixed output resolution, using bilinear interpolation for
RGB and depth maps and nearest-neighbor interpolation for semantic labels. Since the
same crop and resize operation is applied to all aerial modalities, each oblique
input is paired with pixel-aligned aerial RGB, depth, and semantic layout supervision
over the same spatial support.

This crop-and-resize operation changes the effective field of view of the
virtual aerial camera. Intuitively, cropping a smaller aerial patch and resizing
it back to the fixed network resolution is equivalent to applying a digital zoom
to the original nadir view. Rather than changing the camera intrinsic matrix for
each sample, we absorb this zoom factor into the oblique-to-aerial extrinsic
metadata by lowering the effective aerial-camera height. Under the near-nadir
aerial-view assumption, reducing the camera height produces the same
ground-plane scaling effect as increasing the focal length. The updated
transformation therefore keeps the cropped aerial RGB, depth, and semantic
maps geometrically consistent with the projected footprint of the oblique input,
making the aligned samples suitable for projection-based supervision and
evaluation.

We perform automatic quality control after alignment. Grid centers with empty
or invalid aerial annotations, all-water/all-background regions, missing Google
Earth Studio outputs, missing OSM annotations, or incomplete camera metadata
are removed. To filter low-information regions, we scan the aligned semantic
map of each grid cell and remove regions dominated by invalid/background,
water, or green-land pixels. We discard a region when the combined
black/water ratio is at least 80\%, or when the green-land ratio is at least
80\%. We also remove incomplete grid cells with missing rendered views,
missing OSM-derived maps, missing aligned outputs, or missing camera metadata.

\subsection{Geographic Isolation and Data Split}
\label{app:dataset:split}

The city-grid index is used to organize samples before the split. Within each
city, one row-column grid cell corresponds to one geographic region, and all
modalities rendered or rasterized for that cell share the same region
identifier. We therefore do not construct multiple sample groups from the same
grid cell, nor do we mix the retained views from one cell with those from
another cell. Before forming the final data splits, samples are deduplicated
and grouped by their city-grid identifier so that each geographic region is
assigned only once.

For model training and evaluation, we split the real-world data at the city
level rather than at the frame or grid-cell level. Evaluation cities are
completely held out from training: after the split, all valid grid cells and
all retained oblique views from an evaluation city are assigned exclusively to
the evaluation set. Consequently, the real-world training split does not
contain other regions from the same evaluation cities. This city-level
separation reduces the risk that the model benefits from memorizing
city-specific architectural style, Google Earth rendering appearance, or
OSM-derived map statistics.

The real-world evaluation set contains 1,500 held-out oblique-to-aerial pairs
from evaluation cities selected to cover diverse urban styles, including
European historic centers, North American downtown areas, coastal cities, and
high-rise metropolitan regions. The final number of retained cities and grid
cells depends on the automatic quality-control procedure, since regions
dominated by water, invalid/background pixels, or green land are removed before
forming the final splits. Although the training and evaluation samples are
generated using the same Google Earth--OSM construction and alignment protocol,
the evaluation split is geographically separated at the city level: it shares
no cities, grid cells, aerial targets, OSM crops, aligned semantic layouts or depth maps,
or camera metadata with the real-world training split. No additional external
training data are introduced beyond the synthetic and real-world data described
in the paper. The code will be made publicly available upon acceptance.
Additional examples from the Oblique-to-Aerial Dataset are provided on
p.~\pageref{page:supp_dataset_first}. Each group shows an oblique RGB image
and the corresponding aerial RGB image, semantic layout, and depth map.

\section{Implementation Details}
\label{app:implementation}

\subsection{Latent Spatial Understanding}
\label{app:implementation:lsu}

To enable large viewpoint transformation from oblique observations to aerial
views, we introduce a Latent Spatial Understanding (LSU) module based on
Qwen2.5-VL. The goal of LSU is to learn a unified spatial representation by
jointly reasoning over visual appearance, language descriptions, and camera
geometry priors. Different from conventional vision-language models that only
process image and text information, LSU explicitly introduces viewpoint
transformation cues through Pl\"ucker embeddings.

\subsubsection{Spatial Prompt Generation}

Given an input oblique-view image $I$, we first employ a frozen Qwen2.5-VL
model to generate an image-specific spatial description prompt:
\begin{equation}
P_{s}=Q_{\mathrm{frozen}}(I),
\end{equation}
where $P_s$ denotes the generated spatial prompt. The frozen model is used to
provide additional spatial semantic guidance and is kept frozen throughout
optimization.
The fixed prompt template is: \textit{'This is an outdoor urban scene. Describe all the objects in it, including their characteristics and locations.'} Given this instruction, the frozen Qwen2.5-VL generates an image-specific description, which is further encoded as prompt tokens and provided to the subsequent LSU module.

\subsubsection{Pl\"ucker Viewpoint Token Injection}

To explicitly encode the viewpoint transformation between the input oblique
view and the target aerial coordinate system, we introduce Pl\"ucker embeddings
as geometry-aware tokens. Given the camera transformation matrix $T$, the
corresponding Pl\"ucker representation is computed as
\begin{equation}
p=\phi(T),
\end{equation}
where $p\in\mathbb{R}^{6}$ represents the Pl\"ucker coordinates. The geometric
representation is projected into the same embedding space as Qwen2.5-VL tokens:
\begin{equation}
z_p=W_pp+b_p ,
\end{equation}
where $W_p$ and $b_p$ denote learnable projection parameters.

Following common practices for incorporating additional conditions into
vision-language models, the projected Pl\"ucker token is directly appended to
the multimodal token sequence. Specifically, the input sequence of LSU is
formulated as
\begin{equation}
Z=
[
Z_{\mathrm{img}},
Z_{\mathrm{prompt}},
Z_{\mathrm{pl\ddot{u}cker}}
],
\end{equation}
where $Z_{\mathrm{img}}$, $Z_{\mathrm{prompt}}$, and
$Z_{\mathrm{pl\ddot{u}cker}}$ denote image tokens, spatial prompt tokens, and
viewpoint geometry tokens, respectively. The complete sequence is then
processed by Qwen2.5-VL:
\begin{equation}
H=
Q_{\mathrm{Qwen2.5-VL}}(Z),
\end{equation}
producing latent spatial representations that encode visual appearance,
semantic understanding, and viewpoint transformation information. During training, the Pl\"ucker tokens are randomly dropped with a probability
of $10\%$ to improve robustness when camera calibration is unavailable.

\paragraph{Inference-time camera conditioning.}
The default OASIS setting omits camera-pose conditioning at inference. Camera metadata are used offline to construct and align the aerial targets. In OASIS (w/ pose), the Pl\"ucker viewpoint token is supplied through the same conditioning pathway used during training. Both settings use the same trained checkpoint, test images, target aerial crops, and sampling configuration, with no additional training or fine-tuning. Only the availability of the viewpoint condition changes. The default setting is denoted by OASIS in the RGB comparison and FULL in the ablation study, while OASIS (w/ pose) is reported separately.

\subsubsection{Qwen2.5-VL Feature Extraction}

We initialize LSU with the pretrained Qwen2.5-VL model and retain its default
architecture configuration. To preserve hierarchical semantic and spatial
information, we extract intermediate hidden states from multiple transformer
layers instead of using only the final output representation. Specifically,
hidden states from the 6th, 12th, 18th, and 24th transformer layers are
selected:
\begin{equation}
\mathcal{F}
=
\{
F_6,F_{12},F_{18},F_{24}
\}.
\end{equation}
The extracted features are projected into a unified latent space with dimension
768:
\begin{equation}
\hat{F}_i=W_iF_i+b_i,
\end{equation}
where $W_i$ and $b_i$ are learnable projection parameters.

\subsection{DPT Dense Prediction Decoder}
\label{app:implementation:dpt}

We employ a DPT-based decoder to transform the latent spatial representations
produced by LSU into dense multimodal predictions. The decoder receives four
hierarchical feature levels extracted from Qwen2.5-VL. Each feature level is
projected into different channel dimensions:
\begin{equation}
[96,192,384,768].
\end{equation}
The projected features are progressively fused through multi-scale feature
fusion blocks following a coarse-to-fine decoding strategy. Each feature
fusion block contains residual convolution units. Each residual unit consists
of two $3\times3$ convolution layers with SiLU activation. Through hierarchical
feature aggregation, the decoder combines high-level semantic information with
fine-grained spatial details.

\subsection{Multi-task Dense Prediction Heads}
\label{app:implementation:heads}

The DPT decoder maintains three parallel branches for aerial RGB synthesis,
depth estimation, and semantic layout prediction. The branches follow the same
coarse-to-fine RefineNet structure and exchange information through the
cross-attention modules described below. Given their final decoded features
$F_d^{rgb}$, $F_d^{dep}$, and $F_d^{sem}$, the modality-specific output layers
produce
\begin{equation}
\hat{Y}_{rgb}=H_{rgb}(F_d^{rgb}),
\end{equation}
\begin{equation}
\hat{Y}_{depth}=H_{depth}(F_d^{dep}),
\end{equation}
\begin{equation}
\hat{Y}_{sem}=H_{sem}(F_d^{sem}).
\end{equation}
The RGB branch predicts the target aerial appearance, while the depth and
semantic branches recover geometric and semantic structures of the scene.

\subsection{Cross-Attention Fusion}
\label{app:implementation:cross_attention}

To promote structural consistency across the three dense prediction branches,
we insert cross-attention fusion modules into the DPT decoding process. Let
$F_l^{rgb}$, $F_l^{dep}$, and $F_l^{sem}$ denote the RGB, depth, and semantic
features at decoding level $l$, respectively, where each feature map has shape
$B\times C\times H\times W$. We use $\mathcal{R}(\cdot)$ to denote reshaping a
projected feature map into a token sequence in $\mathbb{R}^{B\times N\times C}$,
where $N=H\times W$.

For each branch, the feature of the current modality is used as the query,
while the features from the other two modalities are concatenated along the
channel dimension to construct the key and value. Taking the RGB branch as an
example, we compute
\begin{equation}
Q_l^{rgb}=\mathcal{R}\left(W_q(F_l^{rgb})\right),
\end{equation}
\begin{equation}
K_l^{rgb}=\mathcal{R}\left(W_k([F_l^{dep},F_l^{sem}])\right),
\end{equation}
\begin{equation}
V_l^{rgb}=\mathcal{R}\left(W_v([F_l^{dep},F_l^{sem}])\right),
\end{equation}
\begin{equation}
\Delta Z_l^{rgb}=
\mathrm{Softmax}\left(
\frac{Q_l^{rgb}(K_l^{rgb})^\top}{\sqrt{C}}
\right)V_l^{rgb},
\end{equation}
\begin{equation}
\bar{F}_l^{rgb}=F_l^{rgb}+W_o\left(\mathcal{R}^{-1}
(\Delta Z_l^{rgb})\right).
\end{equation}
The depth and semantic branches are updated symmetrically by using their own
features as queries and the remaining two modalities as keys and values. The
projections $W_q$, $W_k$, $W_v$, and $W_o$ are implemented with
$1\times1$ convolutional layers, and the residual connection preserves the
representation of each modality while incorporating complementary cues from the
other two branches.

Cross-attention is applied at the first stage of the DPT decoder. The first
fusion module operates on the outputs of the second RefineNet stage, and its
fused features are then passed to the first RefineNet stage. The second module
fuses the outputs of this final RefineNet stage before the modality-specific
output convolutions. Consequently, appearance, depth geometry, and semantic
layout can exchange spatial cues during decoding while retaining separate
prediction layers for the three output modalities.

\subsection{Prompt-Conditioned Diffusion Refinement}
\label{app:implementation:diffusion}

After the cross-attention DPT decoder produces coarse multimodal predictions,
we further refine them with modality-specific diffusion decoders. Our modality-specific diffusion decoders are inspired by miniControl~\cite{tan2025ominicontrol}. Let
$\tilde{Y}_m$ denote the DPT prediction for modality
$m\in\{\mathrm{rgb},\mathrm{depth},\mathrm{sem}\}$, and let $P_s$ denote the
semantic description prompt generated by Qwen2.5-VL from the input oblique
image. Each diffusion decoder takes the corresponding DPT prediction as a
spatial condition and the prompt as a semantic condition:
\begin{equation}
Y_m=\mathrm{Diff}_m(\tilde{Y}_m,P_s).
\end{equation}

The DPT prediction provides a reliable coarse structural estimation, while the
semantic prompt provides high-level scene guidance about urban elements,
including buildings, roads, vegetation, and water regions. Therefore, the
diffusion refinement stage focuses on recovering modality-specific details
while maintaining consistency with the global structures predicted by the DPT
decoder.

For RGB refinement, we adopt a conditional flow-matching formulation. During
training, a noisy state is sampled along a linear interpolation path between
Gaussian noise and the ground-truth aerial RGB image. A lightweight conditional U-Net with 7 residual blocks is trained to predict the velocity field, conditioned on the DPT prediction and the semantic prompt. During inference, the sampling trajectory is initialized
from the DPT prediction with partial noise injection and solved using Euler
integration along the learned velocity field.

For depth refinement, the metric depth maps are first converted into continuous
normalized representations before applying flow matching. Specifically, we
apply dataset-level min-max normalization to transform the metric depth values
into the range $[0,1]$:
\begin{equation}
D_n=\frac{D-D_{\min}}{D_{\max}-D_{\min}},
\end{equation}
where $D_{\min}$ and $D_{\max}$ are computed from the entire training set.
Invalid depth pixels are excluded using the corresponding validity masks during
optimization. The diffusion decoder therefore performs refinement in the
normalized depth space.

For semantic refinement, our semantic annotations are obtained from OpenStreetMap
(OSM) and contain five principal categories: roads, buildings, green spaces,
construction sites, and water areas. Following the default OSM semantic color
mapping, each category is represented by a predefined RGB color. Since
semantic class indices do not form a meaningful Euclidean space for continuous
flow interpolation, we convert the discrete semantic labels into one-hot
representations before applying flow matching:
\begin{equation}
E_a=\mathrm{OneHot}(S_a),
\end{equation}
where $S_a$ denotes the semantic class map and $E_a$ denotes the corresponding
continuous semantic representation. The diffusion decoder is optimized in this
one-hot semantic space. During inference, the predicted semantic representation
is converted into discrete categories:
\begin{equation}
\hat{S}_a=\arg\max_c \hat{E}_{a,c},
\end{equation}
where $\hat{E}_{a,c}$ denotes the predicted probability of class $c$. The
final semantic maps are reconstructed by mapping the predicted categories back
to their corresponding RGB colors according to the OSM semantic color mapping.

All three modality-specific diffusion decoders follow the same
prompt-conditioned refinement framework but operate on modality-specific
continuous representations. The overall diffusion training objective is:
\begin{equation}
\mathcal{L}_{stage2}
=
\lambda_{rgb}\mathcal{L}_{rgb}^{diff}
+
\lambda_{depth}\mathcal{L}_{depth}^{diff}
+
\lambda_{sem}\mathcal{L}_{sem}^{diff}.
\end{equation}

Specifically, given the continuous target representation
$M_a\in\{I_a,D_n,E_a\}$ and Gaussian noise $\epsilon$, the intermediate state
is constructed as:
\begin{equation}
M_t=(1-t)\epsilon+tM_a,
\end{equation}
where $t\in[0,1]$ denotes the interpolation timestep. The target velocity is
defined as:
\begin{equation}
v_t=M_a-\epsilon .
\end{equation}

The conditional flow-matching objective for each modality is formulated as:
\begin{equation}
\mathcal{L}_{fm}^{M}
=
\mathbb{E}_{t,M_t}
\left[
\left\|
v_{\theta}^{M}(M_t,t,\tilde{M}_a,P_s)-v_t
\right\|_2^2
\right],
\end{equation}
where $\tilde{M}_a$ denotes the corresponding DPT prediction and $P_s$
denotes the semantic scene description prompt.

During inference, instead of starting from pure Gaussian noise, we initialize
the flow trajectory from the DPT prediction:
\begin{equation}
M_{t_0}
=
(1-t_0)\epsilon+t_0\tilde{M}_a ,
\end{equation}
where $t_0$ controls the initialization position along the flow trajectory.
We set $t_0=0.8$ and use 20 Euler integration steps for all three modalities.
Starting from $M_{t_0}$, the learned velocity field is integrated to obtain the
final refined prediction.

\subsection{Semantic Description Language Head}
\label{app:implementation:language_head}

In addition to the three dense outputs, OASIS uses the standard
language-modeling head of Qwen2.5-VL~\cite{bai2025qwen2} to generate structured
semantic layout descriptions. The target descriptions are derived from the
OSM-based semantic annotations in our dataset and represent the semantic
categories and their corresponding color mappings in a JSON format. We retain
the official architecture and pretrained initialization, and fine-tune the
language head using the supervised fine-tuning pipeline of Qwen2.5-VL with these
structured annotations. Conditioned on the learned multimodal representation,
the language head provides a compact semantic description of the urban layout.

\subsection{Training Strategy}
\label{app:implementation:training}

We adopt a progressive training strategy to efficiently adapt the pretrained
vision-language model. In the first stage, the pretrained Qwen2.5-VL backbone
is frozen, and only the newly introduced LSU projection layers and dense
prediction decoder are optimized. After the newly introduced modules converge,
the upper transformer layers of Qwen2.5-VL are gradually unfrozen for joint
optimization. This strategy enables effective task adaptation while preserving
the general visual-language knowledge learned from large-scale pretraining.

\section{Depth and Semantic Evaluation}
\label{app:depth_sem_evaluation}

\subsection{Evaluation Protocol}

The depth and semantic comparisons use the evaluation split described in
Section~\ref{app:dataset:split}. OASIS uses the FULL configuration and produces
the final diffusion-refined outputs from an oblique RGB image without camera
pose input at inference. Depth Anything V2~\cite{yang2024depthv2} and GPT-image-2~\cite{openai_gptimage2_2025}
are evaluated for depth prediction, while SAM~3~\cite{carion2026sam} and
GPT-image-2 are evaluated for semantic layout estimation. These baselines
receive the corresponding ground-truth aerial RGB image and are not
fine-tuned on our dataset. Depth Anything V2 uses a relative-depth model.
Additional qualitative comparisons of aerial depth maps and semantic
layouts are provided on
pp.~\pageref{page:supp_depth_sem_first}--\pageref{page:supp_depth_sem_last}.

\subsection{Depth Evaluation}

For depth evaluation, the ground-truth field $H_i$ is stored as
a 16-bit unsigned integer image whose pixel values represent heights in
meters. For each image $i$, we first compute its minimum, maximum, and
height range before resizing:
\begin{equation}
	\begin{aligned}
		a_i &= \min_{p} H_i(p), \qquad b_i = \max_{p} H_i(p),\\
		s_i &= \max(b_i-a_i,10^{-6}).
	\end{aligned}
\end{equation}
The ground-truth field is resized to 768 using nearest-neighbor
interpolation, yielding $G_i$. Let $P_i$ denote the exported 8-bit
prediction image. Its values are normalized and restored to metric heights
as
\begin{equation}
	p_i=P_i/255, \qquad \widehat{H}_i=p_i s_i+a_i.
\end{equation}
Let $\Omega_i$ contain all pixels of the evaluation grid. The per-image
RMSE is computed as
\begin{equation}
	\mathrm{RMSE}_i=
	\sqrt{\frac{1}{|\Omega_i|}\sum_{p\in\Omega_i}
		\bigl(\widehat{H}_i(p)-G_i(p)\bigr)^2}.
\end{equation}
RMSE is reported in meters. The dataset-level normalization used during
training is described separately in
Section~\ref{app:implementation:diffusion}.

\subsection{Semantic Evaluation}

We report mIoU and OA over the five semantic categories defined in
Section~\ref{app:implementation:diffusion}. For SAM~3, the text prompts
are grouped by evaluation category as follows:
\begin{center}
    \small
    \begin{tabular}{@{}p{0.30\linewidth}p{0.64\linewidth}@{}}
        \toprule
        Category & Text prompts \\
        \midrule
        Roads & \texttt{road}, \texttt{highway} \\
        Buildings & \texttt{building}, \texttt{house} \\
        Green spaces & \texttt{grass}, \texttt{trees} \\
        Construction sites & \texttt{construction site}, \texttt{excavation} \\
        Water areas & \texttt{water}, \texttt{river} \\
        \bottomrule
    \end{tabular}
\end{center}
The prompt groups with implementation keys \texttt{highway},
\texttt{building}, \texttt{green lands}, \texttt{construction}, and
\texttt{water} correspond to these five evaluation categories,
respectively.

\section{Additional Qualitative Results}
\label{app:additional_qualitative_results}

We provide additional qualitative results of OASIS on the evaluation set.
Additional 3D reconstruction results are presented on
p.~\pageref{page:supp_reconstruction_first}, following the format of
Fig.~4 in the main paper.

Additional aerial RGB synthesis comparisons and multimodal outputs of
OASIS are presented on
pp.~\pageref{page:supp_rgb_first}--\pageref{page:supp_rgb_last},
following the format of Fig.~3 in the main paper.

Additional comparisons of aerial depth maps and semantic layouts are
presented on
pp.~\pageref{page:supp_depth_sem_first}--\pageref{page:supp_depth_sem_last}.
The left and right groups show depth and semantic results, respectively.
OASIS (FULL) takes an oblique RGB image without camera-pose input,
whereas the baselines receive the corresponding ground-truth aerial RGB
image. DA and GPT denote Depth Anything V2 and GPT-image-2, respectively.

\AtEndDocument{%
	\clearpage
	\onecolumn
	\ifdefined\nolinenumbers
	\nolinenumbers
	\fi
	\ClearShipoutPicture
	
	\supporiginalpdfpage{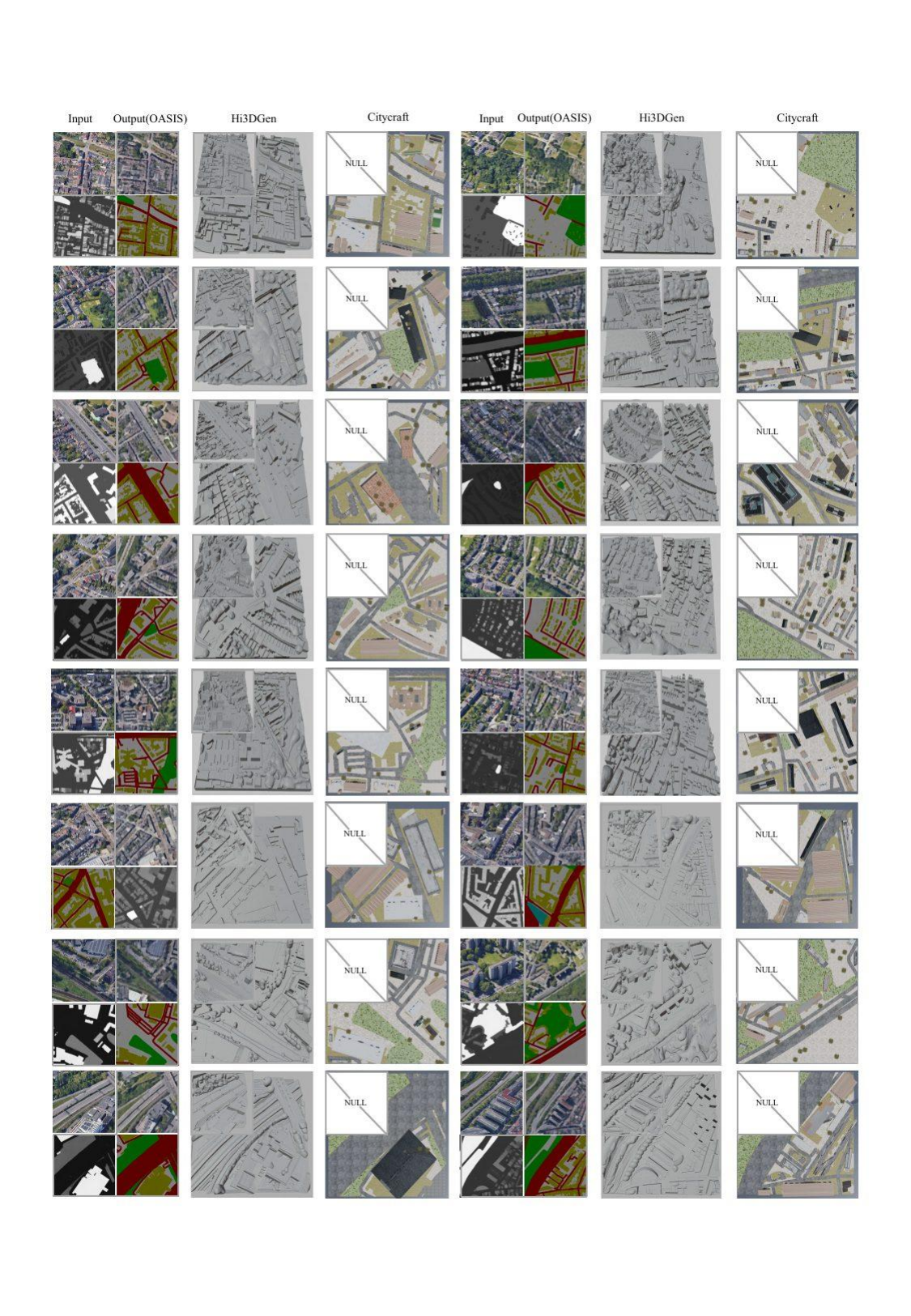}{1}
	{\label{page:supp_reconstruction_first}}
	
	\supporiginalpdfpage{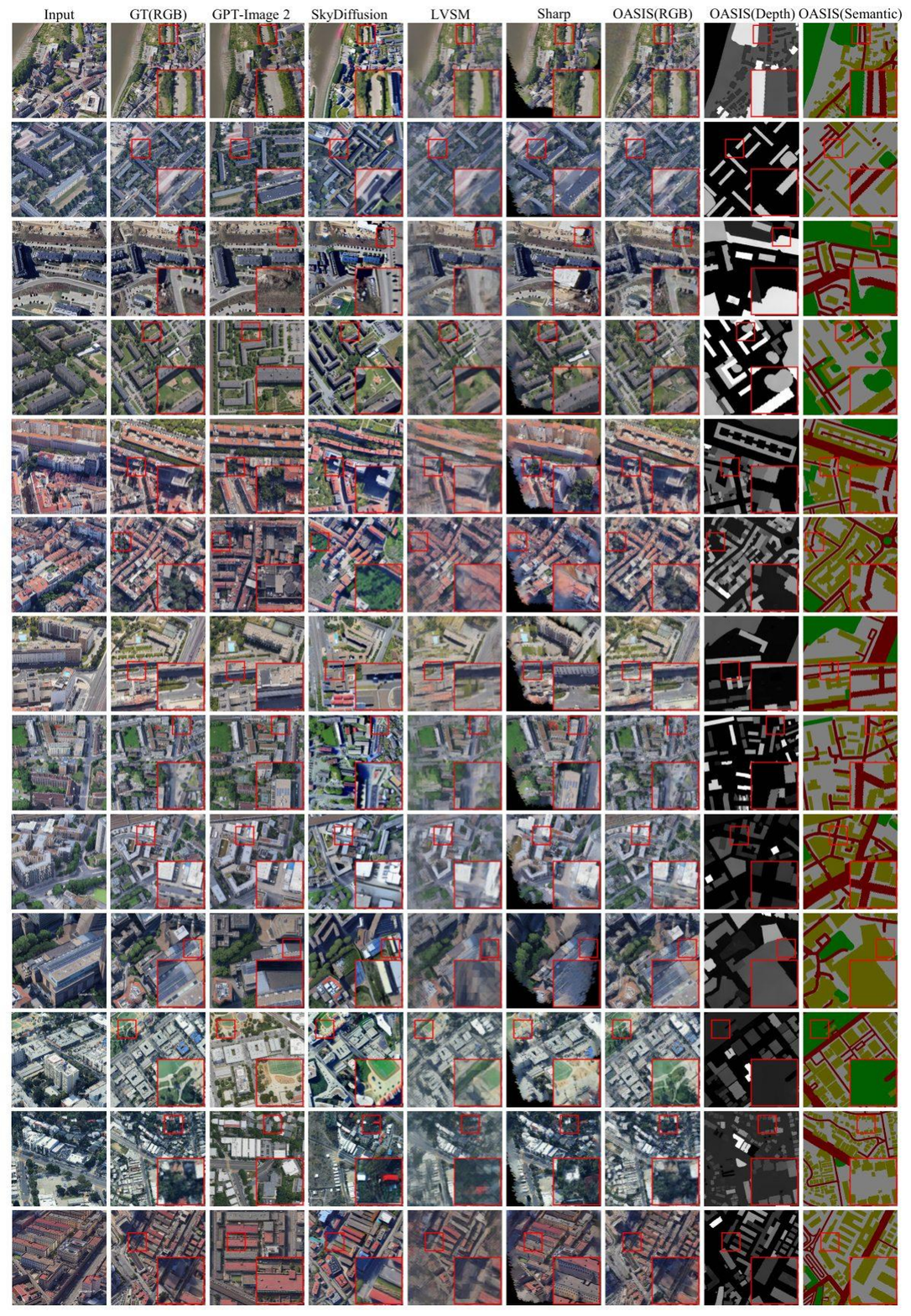}{1}
	{\label{page:supp_rgb_first}}
	\supporiginalpdfpage{fig/media/supp_fig2.pdf}{2}{}
	\supporiginalpdfpage{fig/media/supp_fig2.pdf}{3}
	{\label{page:supp_rgb_last}}
	
	\supporiginalpdfpage{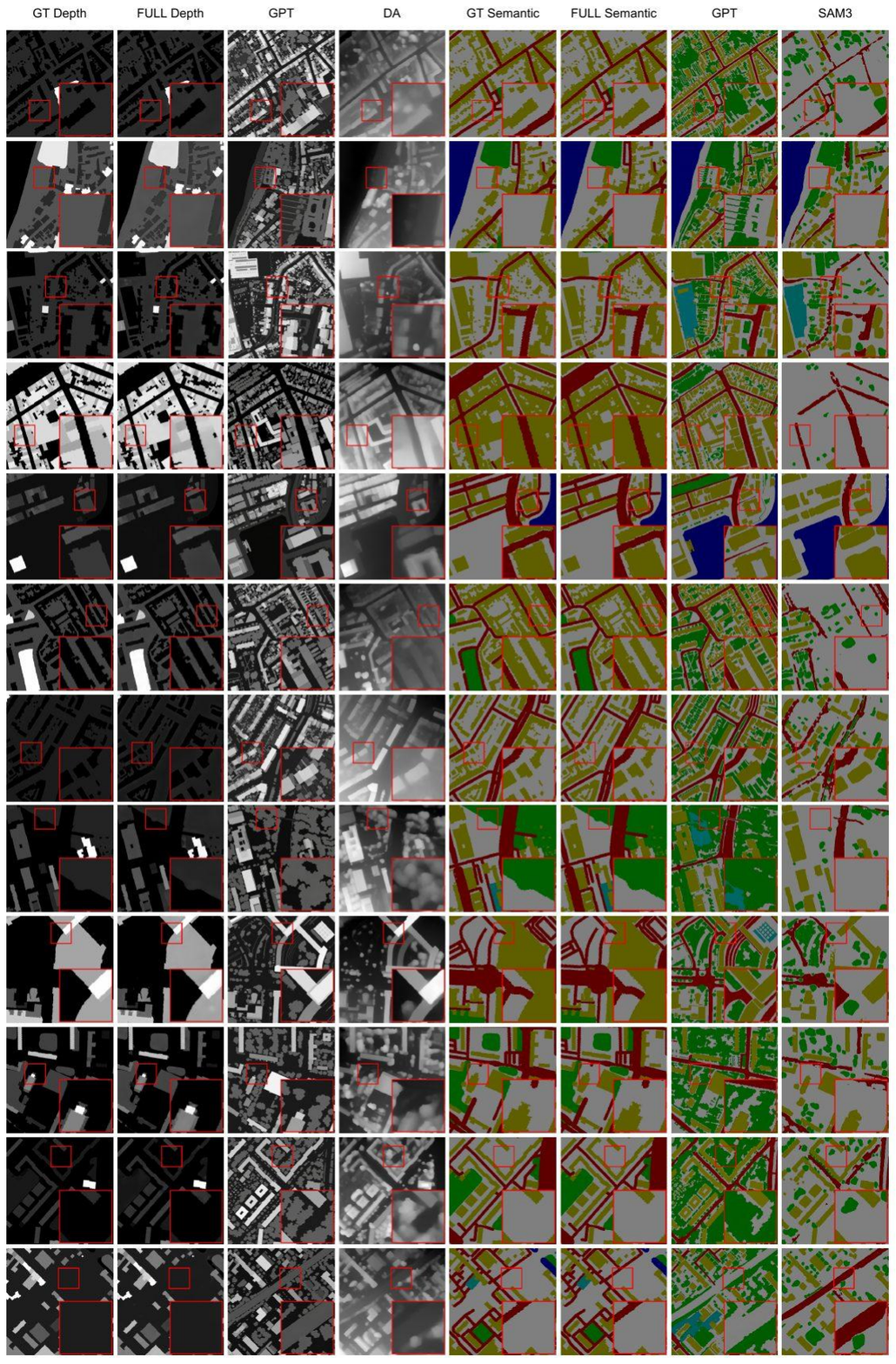}{1}
	{\label{page:supp_depth_sem_first}}
	\supporiginalpdfpage{fig/media/supp_fig2_2.pdf}{2}{}
	\supporiginalpdfpage{fig/media/supp_fig2_2.pdf}{3}
	{\label{page:supp_depth_sem_last}}
	
	\supporiginalpdfpage{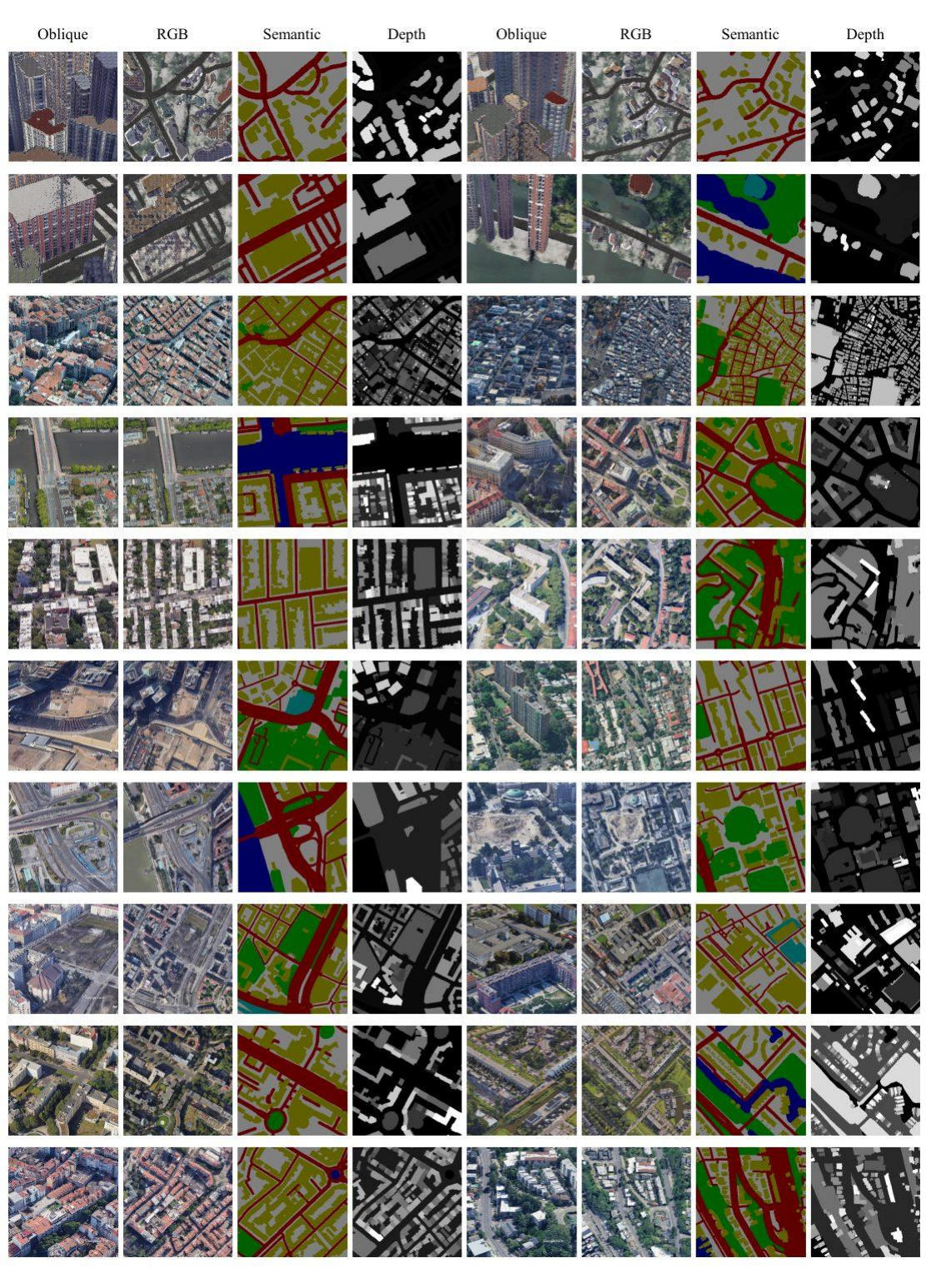}{1}
	{\label{page:supp_dataset_first}}
}
{
    \small
    \bibliographystyle{ieeenat_fullname}
    \bibliography{sample-base}
}
